\documentclass[conference]{IEEEtran}
\IEEEoverridecommandlockouts
\usepackage{cite}
\usepackage{amsmath,amssymb,amsfonts}
\usepackage{algorithmic}
\usepackage{graphicx}
\usepackage{textcomp}
\usepackage{xcolor}
\usepackage[scr]{rsfso}
\usepackage{booktabs}
\def\BibTeX{{\rm B\kern-.05em{\sc i\kern-.025em b}\kern-.08em
    T\kern-.1667em\lower.7ex\hbox{E}\kern-.125emX}}
\begin{document}

\title{Image-Based Modeling of Viscoelastic Effects in Human Lung Mechanics\\

\thanks{This work was supported by the National Institutes of Health (R00HL138288 and R56HL172052 to R.A.).}
}

\author{Emilio A. Mendiola$^{1}$, Sunder Neelakantan$^{1}$, Kyle J. Myers$^{2}$, Rahim Rizi$^{3}$, Reza Avazmohammadi$^{1,*}$
\thanks{$^{1}$E.A.M., S.N., and R.A. are with the Department of Biomedical Engineering, Texas A\&M University, College Station, TX, USA, $^{2}$K.J.M. is with the Hagler Institute for Advanced Study, Texas A\&M University, College Station, TX, USA, $^{3}$R.R. is with the Department of Radiology, Perelman School of Medicine, University of Pennsylvania, Philadelphia, PA, USA}%
\thanks{*{\tt\small rezaavaz@tamu.edu}}
        }

\maketitle

\begin{abstract}
Lung function is fundamentally governed by the biomechanical properties of the parenchyma, yet many computational models simplify it to a purely elastic medium to reduce complexity. Such simplifications risk overlooking the time-dependent behaviors that \textcolor{black}{may be altered in} diseased states. This study investigates the influence of parenchymal viscoelasticity using a high-fidelity, patient-specific computational framework. A 3D finite-element model of the human lung was reconstructed from CT data, featuring an anatomically extended airway tree generated via a \textcolor{black}{space-filling} algorithm. Simulations were performed to compare purely elastic and viscoelastic constitutive \textcolor{black}{behavior during the respiratory cycle, implementing separate volumetric and deviatoric dissipation rates}. Results demonstrate that elastic models fail to capture energy dissipation and viscoelastic models exhibit distinct pressure-volume hysteresis loops and differences in volume-time responses. These findings suggest that incorporating time-dependent material properties may be important for accurately estimating the work of breathing and identifying early mechanical markers of pathologies such as emphysema.
\end{abstract}

\begin{IEEEkeywords}
Lung biomechanics, biophysical modeling, \textcolor{black}{viscoelasticity}, lung parenchyma, finite-element modeling
\end{IEEEkeywords}

\section{Introduction}
Lung function is intrinsically linked to the biomechanical behavior of the lung parenchyma. Pathologies such as acute respiratory distress syndrome (ARDS), emphysema, and ventilator-induced lung injury (VILI) are characterized by profound alterations in these biomechanical properties. Such changes impair respiratory efficiency, particularly because lung recoil is a passive mechanical process, leading to inadequate oxygenation and carbon dioxide clearance. Furthermore, the biomechanical environment modulates cellular remodeling via mechanotransduction \cite{Suki2003,Suki2013}. This suggests that the early characterization of adverse remodeling is critical for improving long-term clinical outcomes for patients with respiratory disease.

A fundamental mechanical characteristic of the lung parenchyma is its viscoelastic behavior, a time-dependent response common to most biological soft tissues \cite{Suki1994,Denny2000-uf}. In the lung, the distribution of stress and strain acts as a key modulator of mechanotransduction, governing how cells remodel the extracellular matrix in response to breathing \cite{Neelakantan2022-zy}. In pathological states, these mechanical signals become drivers of disease progression. In ARDS and VILI, the parenchyma is subjected to volutrauma and barotrauma, where excessive strain leads to the rupture of the alveolar-capillary barrier and triggers an inflammatory cascade \cite{Han2015-gb,Slutsky2013-ah}. Conversely, in emphysema, the proteolytic destruction of elastin fibers results in a loss of elastic recoil and a paradoxical increase in compliance, leading to air trapping and altered strain distributions that further weaken the remaining alveolar septa \cite{Goldklang2016-zb}.

Viscoelasticity modulates these behaviors by introducing a temporal dimension to the stress-strain relationship; it allows the tissue to exhibit stress relaxation, which can attenuate potentially damaging peak loads during sustained inflation, and hysteresis, which represents the energy dissipated during each respiratory cycle \cite{Demory2008,Neelakantan2026-CBM}. Despite the functional significance of these viscous effects, current computational modeling approaches often simplify the parenchyma to a purely elastic medium to minimize computational complexity and cost \cite{Aviles-Rojas2022-bg,AVILESROJAS2025,Neelakantan2022-zy,Neelakantan2026-de}. Such simplifications, however, risk obscuring the nuanced mechanical alterations and energy-dissipation behaviors that are critical to organ-level respiratory function, particularly when predicting the threshold for tissue failure in the diseased lung.

\begin{figure}[h!]
        \centering
        \includegraphics[width=0.8\linewidth]{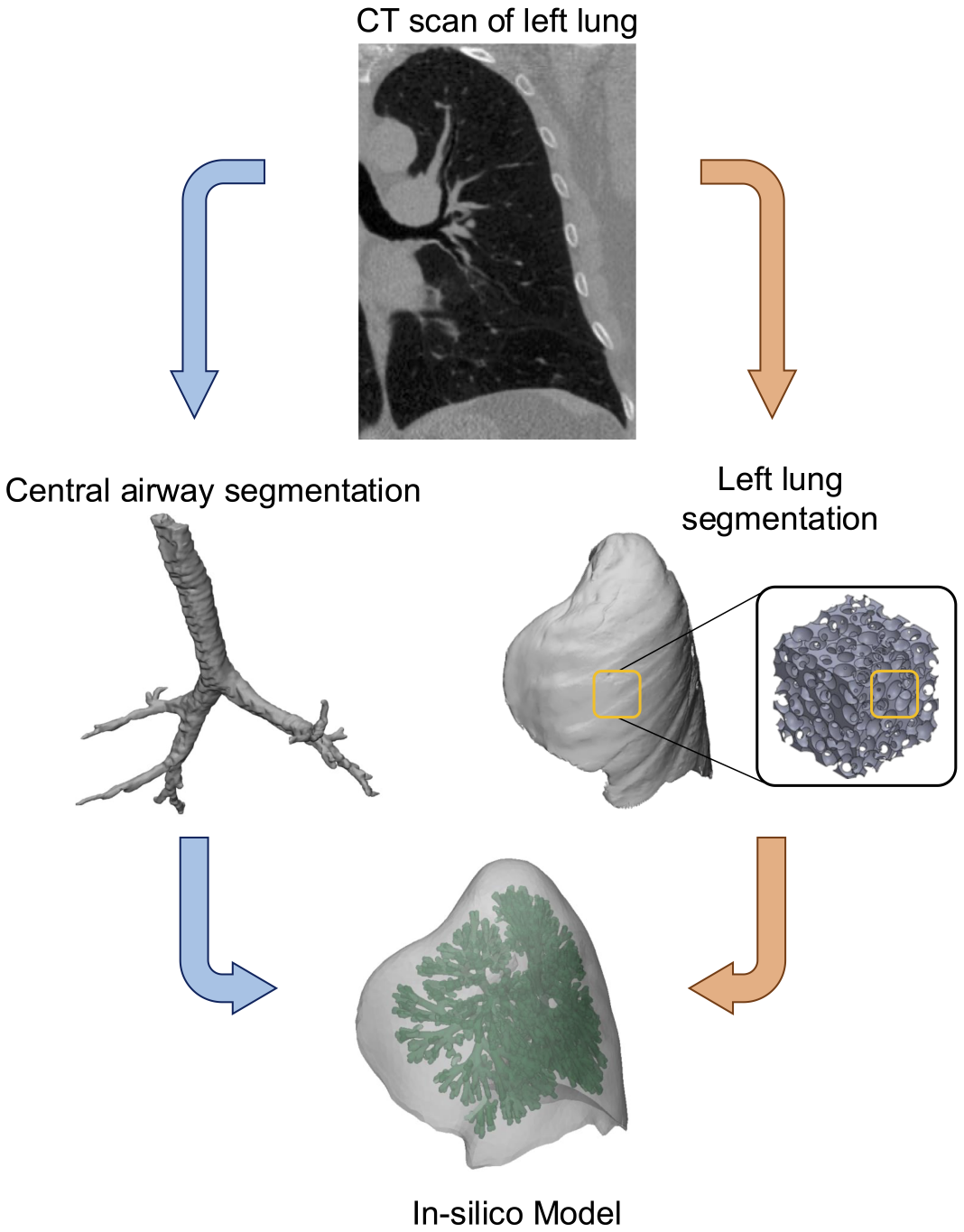}
    \caption{Segmentation and reconstruction of lung geometry from CT scans. Central airways and the left lung were segmented from CT scans. The central airway was extended using a synthetic tree-growth algorithm, and the resulting geometry was combined with the left lung geometry.}
    \label{fig:lung_methods}
\end{figure}

The objective of this study is to compare the effects of purely elastic and viscoelastic constitutive modeling frameworks on the pressure-volume (P-V) lung behavior using a high-fidelity, image-based computational approach. To this end, we developed a 3D finite element (FE) model of the human lung, reconstructed from in vivo CT data to capture patient-specific geometry. \textcolor{black}{An established viscoelastic constitutive framework, extended to incorporate separate volumetric and deviatoric dissipation rates, is} utilized to simulate the mechanics of both inspiration and exhalation and conduct a direct comparison between traditional elastic constitutive models and more complex viscoelastic representations. By evaluating these models across the full respiratory cycle, we aim to reveal the specific impact of viscous dissipation on lung expansion and recoil. Ultimately, this work seeks to determine the necessity of incorporating time-dependent material properties to accurately predict organ-level lung function and assess disease-driven mechanical remodeling.

\section{Methods}

\subsection{CT Lung Reconstruction and FE Model Development}

A representative healthy male patient scan (n=1) was obtained from the EMPIRE10 repository \cite{EMPIRE10}. The lung and central airways were segmented \textcolor{black}{at the end-expiratory state} using Materialise Mimics, with subsequent surface reconstruction performed in Materialise 3-matic. An overview of this process is shown in Figure \ref{fig:lung_methods}. 

To capture the distal lung architecture, the segmented central airways (up to the third generation) were extended \textcolor{black}{downstream using a space-filling algorithm adapted} from Tawhai et al. \cite{Tawhai2000}. Briefly, \textcolor{black}{a vector was defined between the origin of the main bronchus and the lung’s center of mass. An} airway was generated along this vector, with a length of 0.3 times the distance between the two points. Next, the lung was split into two halves \textcolor{black}{of roughly equal volume using a plane that passed through the distal endpoint of the generated airway.} The process was repeated \textcolor{black}{within each region} until the desired number of airway generations was reached or the airways reached the lung surface. The radii of the airway branches were set according to the branching generation based on the study by Weibel et al. \cite{Weibel1962}. The airway tree was trimmed after 13 generations to prevent extremely small airway radii, which would otherwise have made it difficult to generate the finite element mesh \cite{Neelakantan2024b}.

The FE mesh was developed in Materialise 3-matic. The airway lumens and walls were subtracted from the lung volume, yielding a domain representing the porous parenchymal tissue. This subtraction exposed the internal surface area, facilitating air-pressure loading of the porous parenchymal domain.

\subsection{Viscoelastic Constitutive Modeling}

Viscoelastic FE simulations were performed to investigate the influence of time- and rate-dependent mechanical effects on lung mechanics. To capture the viscoelastic behavior of the parenchyma, we extended a standard linear solid (SLS) model implementation by Lef\`evre et al. \cite{Lefevre2024-aq, Mendiola2026-iw} to account for dissipation of energy associated with volumetric deformation. The model is formulated through two thermodynamic potentials denoted by $\psi$ and $\phi$. The free energy function,

{
\color{black}
\begin{equation} \label{Eqn:free_energy}
    \psi(\text{\bf{F}}, \text{\bf{C}}^\nu) = \psi^{Eq}(\text{\bf{F}}) + \psi^{NEq}(\text{\bf{F}}, \text{\bf{C}}^\nu),
\end{equation}
}
\noindent describes the energy stored via elastic deformation. In this expression, $\psi^{Eq}$ is a non-negative function characterizing elastic energy storage at thermodynamic equilibrium, while $\psi^{NEq}$ represents the additional energy storage at non-equilibrium states (i.e., the portion eventually dissipated). The symmetric second-order tensor $\text{\bf{C}}^\nu = {\text{\bf{F}}^{\nu}}^T \text{\bf{F}}^{\nu}$ serves as an internal state variable representing the viscous component of the deformation gradient \textbf{F}. \textcolor{black}{To account for the volumetric energy dissipation observed in pulmonary parenchyma, the potential $\phi$ is decomposed into deviatoric and volumetric parts~\cite{Daphalapurkar2023-yf,Reese1998-xt} by decomposing the internal variable as $\textbf{C}^{\nu}= (J^{\nu})^{2/3}\bar{\textbf{C}}^{\nu}$, where $J^{\nu} =\sqrt{\text{det}(\textbf{C}^{\nu})}$ is the viscous part of the volume ratio $J = \text{det}(\bf{F})$, and $\bar{\textbf{C}}^{\nu}$ is the deviatoric part of $\textbf{C}^\nu$.} The dissipation potential takes the form:
{\color{black}
\begin{equation} \label{Eqn:dissipation}
    \phi(\textbf{C}^{\nu}, \dot{\textbf{C}}^{\nu}) =
    \frac{1}{2}\dot{\bar{\textbf{C}}}^{\nu} \cdot \mathscr{A} (\bar{\textbf{C}}^{\nu}) \dot{\bar{\textbf{C}}}^{\nu} + \frac{\eta_{vol}}{2} \left( \frac{\dot{J}^\nu}{J^\nu} \right)^2 ,
\end{equation}
}
\noindent \textcolor{black}{where $\dot{\bar{\textbf{C}}}^{\nu}$ and $\dot{J}^\nu$ are the material time derivatives of $\bar{\textbf{C}}^{\nu}$ and $J^\nu$, respectively,} $\mathscr{A}$ is the fourth-order viscosity tensor, $\eta_{vol}$ is a non-negative scalar material volumetric viscosity function, and the dot operator denotes double contraction. The first term,  $\mathscr{A}$, characterizes the deviatoric dissipation and is defined as:

\begin{equation}
    \mathscr{A}_{ijkl}(\text{\bf{F}}, \text{\bf{C}}^\nu) = \frac{\eta_{dev}}{2} (C^{\nu}_{il})^{-1} (C^{\nu}_{jk})^{-1},
\end{equation}

\noindent where $\eta_{dev}$ is a non-negative scalar material deviatoric viscosity function. The second term in Eqn \ref{Eqn:dissipation} introduces the volumetric dissipation, characterized by the scalar volumetric viscosity $\eta_{vol}$.

The evolution equations for the internal variables result in \textcolor{black}{two relaxation} processes: (i) a deviatoric relaxation process linked to the relaxation time $\tau_{dev} = \eta_{dev}~/~2~\psi^{NEq}_{{\bar{I}_1}^e}$, governing the deviatoric viscous flow, and (ii) a volumetric relaxation process linked to the volumetric relaxation time $\tau_{vol} \propto \eta_{vol}~/~\kappa$, governing the rate-dependent volume response, where $\kappa$ is the bulk modulus of the non-equilibrium branch. In all our simulations, we set $\tau_{dev} = \tau_{vol}$.

\begin{figure}[h!]
        \centering
        \includegraphics[width=0.8\linewidth]{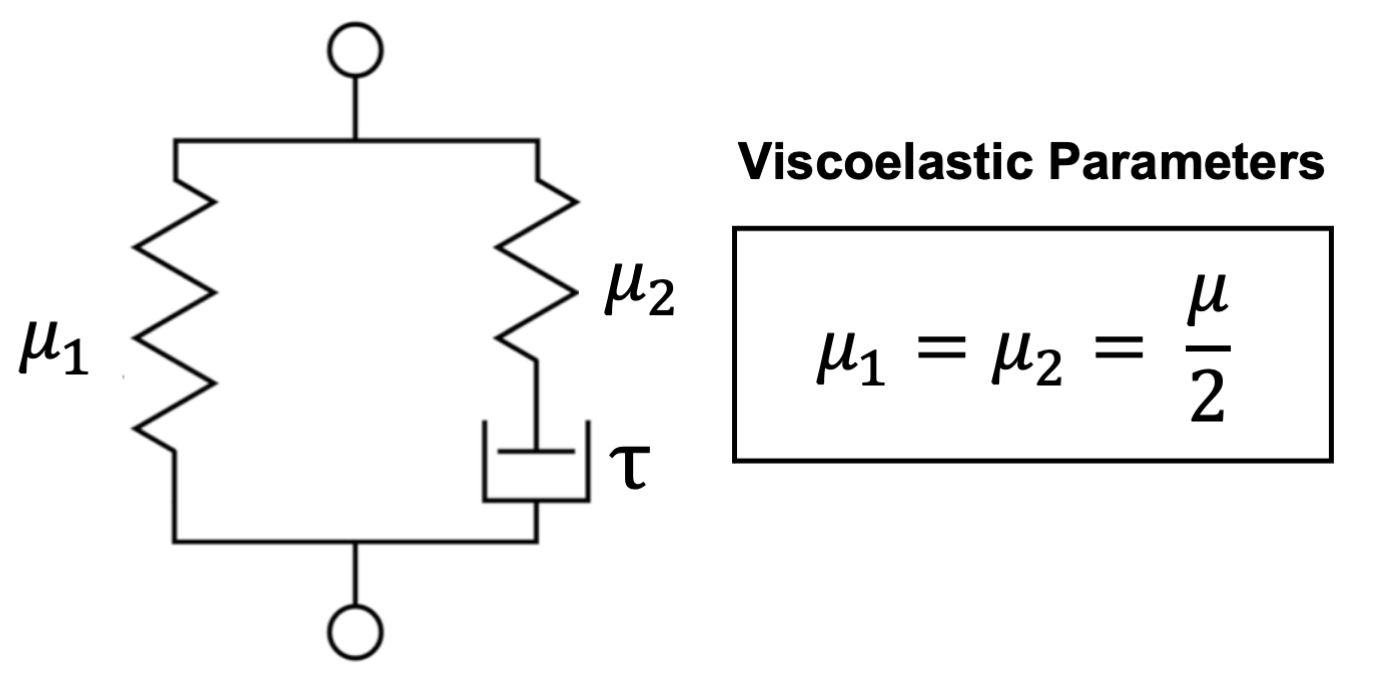}
    \caption{\textcolor{black}{Standard linear solid (SLS) model implemented for viscoelastic simulations. The schematic illustrates the material parameters \{$\mu_1$, $\mu_2$\} that govern the hyperelastic behavior of the SLS model via the strain energy function defined in Eqn. \ref{W}. These two parameters were calculated such that, at the limit of negligible viscosity, the equilibrium and non-equilibrium contributions (Eqn. \ref{Eqn:free_energy}) equal the total hyperelastic behavior of the compartment defined by $\mu$.}}
    \label{fig:SLS}
\end{figure}

The rheological representation of the SLS model and the corresponding mechanical parameters are illustrated in Figure \ref{fig:SLS}.

\textcolor{black}{In our implementation, both $\psi^{Eq}$ and $\psi^{NEq}$ take the same form. A poroelastic material formulation was chosen in this study. The bulk soft tissue was assumed to be a compressible Neo-Hookean hyperelastic material. The Neo-Hookean material model was chosen because it is a common nonlinear model used to model lung parenchyma \cite{Rausch2011, Berger2015, Sarabia-Vallejos2019}, and this formulation allows the tissue to be modeled as compressible. The strain energy functions take the form:}

\begin{align} \label{W}
        \psi^{Eq}(\text{\bf{F}}) = \frac{\mu_1}{2}\left(\bar{I}_1-3\right)+\frac{\kappa}{16}\left(J^4-1-4\ln{J}\right), \\
        \psi^{NEq}(\text{\bf{F}}, \text{\bf{C}}^\nu) = \frac{\mu_2}{2}\left({\bar{I}_1}^e-3\right) +\frac{\kappa}{16}\left[{\left(J^e\right)}^4-1-4\ln{J^e}\right],
\end{align}

\noindent where $\mu_1 = \mu_2 = \mu/2$ in which $\mu$ is the shear modulus, and $\kappa$ is the bulk modulus. The parameters \{$\mu_1$, $\mu_2$\} were calculated as functions of the shear modulus $\mu$ such that, at the limit of negligible viscosity, the equilibrium and non-equilibrium contributions (Eqn. \ref{Eqn:free_energy}) equal the total hyperelastic behavior of the lung defined by $\mu$. $\bar{I}_1$ is \textcolor{black}{defined as $\bar{I}_1=\text{tr}\;{\bf \bar{C}}$, where $\mathbf{C}=\mathbf{F}^T\mathbf{F}$ is the right Green deformation tensor, and ${\bf \bar{C}}=J^{-2/3}{\bf C}$. The variable ${\bar{I}_1}^e$ is defined as $\bar{I}_1^e=J^{-2/3}\text{tr}[{\bf C}~({\bf C}^\nu)^{-1}]$ \textcolor{black}{and $J^e = J/J^{\nu}$ is the elastic part of the volume ratio.}} The total Cauchy stress \textbf{T} was calculated as:
\begin{equation}
\textbf{T} = \frac{1}{J}\, {\bf F}\,\frac{\partial \psi}{\partial {\bf E}}\, {\bf F}^{T}.
\end{equation}

To characterize the sensitivity of the organ-level response to material time-dependency, a spectrum of viscoelastic behaviors was investigated by systematically varying the relaxation time constant ($\tau$). This approach allowed quantification of how different rates of stress relaxation—ranging from rapid dissipation to prolonged viscous lag—affect the overall mechanics of lung expansion and recoil.


\subsection{In-silico Modeling of Lung Biomechanics}

Simulations of lung inhalation and expiration were carried out in ABAQUS. Time-dependent fluid (air) pressure (as a linear ramp) was applied as input on the entire luminal surface of the airways interfacing with the parenchymal tissues. Because the lung tissue was modeled as a poroelastic material, the applied fluid pressure perfused into the tissue, resulting in lung expansion. The maximum pressure was set to 20 cm H\textsubscript{2}O. At the end-inspiration timepoint, the applied pressure was linearly decreased to simulate expiration. Increases in pressure lead to fluid (air) perfusion in the lungs, which simulates mechanical ventilation. \textcolor{black}{The regions surrounding the airways were held fixed and the change in lung volume was computed as a function of the applied air pressure.} The constitutive model parameters were taken from the available literature and are presented in Table \ref{Tab:params}.


\begin{table}[h!]
\centering
 \renewcommand{\arraystretch}{1.25}
	\caption{Parameters used in the poroelastic constitutive model. Values based on data used in literature \cite{Dewilde1981,Berger2015}.}
	\begin{tabular}{ccc}
		\toprule
		Variable (Units) & Physical significance & Value\\
        \hline
        $\mu$ (kPa) & Shear modulus & 2.92   \\
        $\kappa$ (kPa) & Bulk modulus & 0.25  \\
		\bottomrule	
	\end{tabular}
	\label{Tab:params}
\end{table}

\section{Results}

\subsection{Pressure-Volume (P-V) Relationships and Hysteresis}
\begin{figure}[h!]
        \centering
        \includegraphics[width=\linewidth]{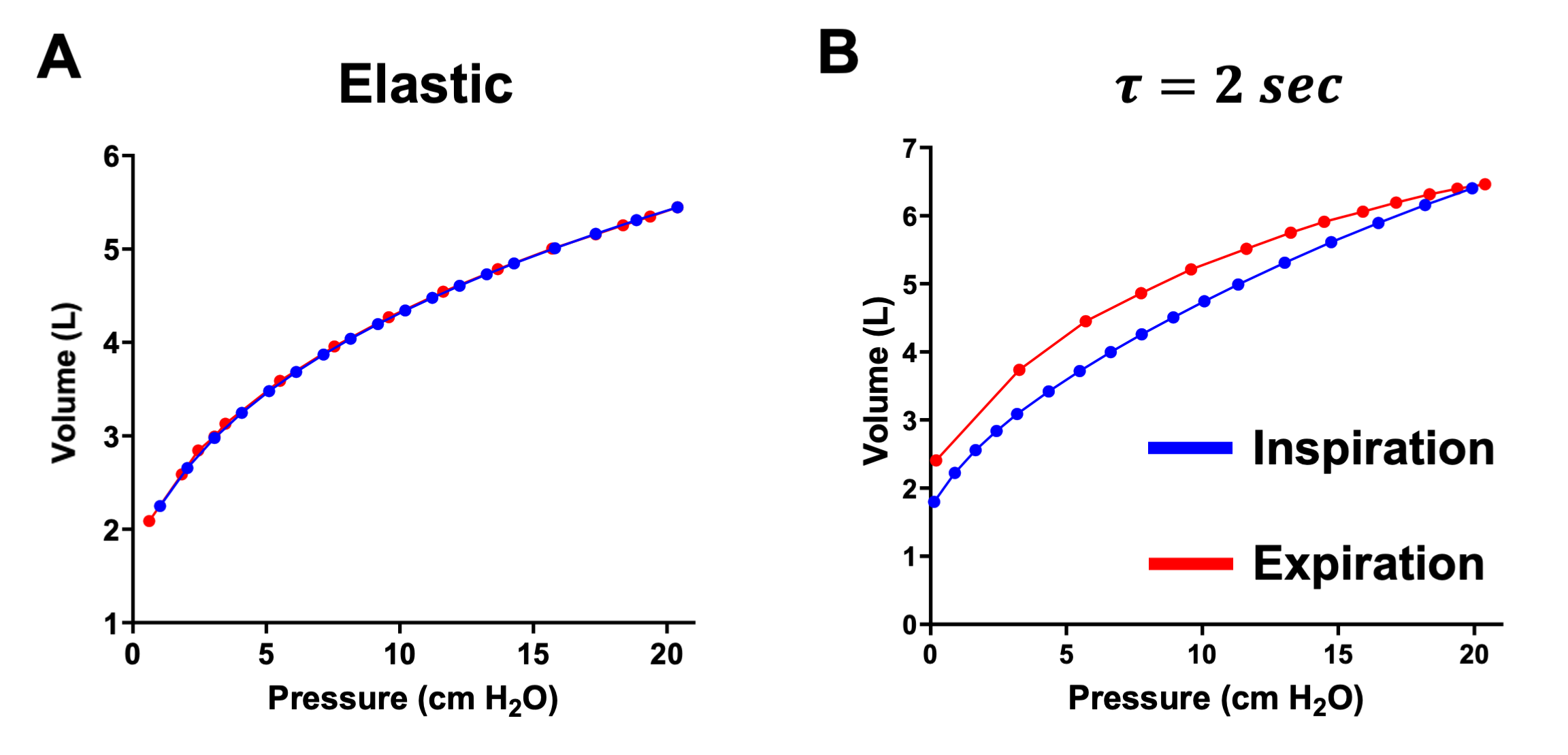}
    \caption{Pressure-volume curves showing inhalation (blue) and exhalation (red) curves for the lung models with (\textbf{A}) purely elastic behavior and (\textbf{B}) viscoelastic behavior.}
    \label{fig:PV_curves}
\end{figure}

\textcolor{black}{The purely elastic model exhibited a singular, reversible path where the expiratory curve retraced the inspiratory limb (Fig. \ref{fig:PV_curves}A)}. In contrast, the viscoelastic simulations demonstrated a distinct hysteresis loop, representing the energy lost due to internal tissue friction and viscous resistance during the breathing cycle (Fig. \ref{fig:PV_curves}B). The application of an intermediate relaxation time reflected a \textcolor{black}{notable} difference between pressure application and parenchymal expansion. In the viscoelastic simulation, the P-V relationship shifted toward higher residual \textcolor{black}{end-expiratory model volume}, indicating the effect of material creep, where the tissue did not have sufficient time to fully recoil to its baseline state. Thus, the purely elastic simulation underestimates end-inspiratory volume relative to the viscoelastic model under the same loading. These results indicate that excluding the physiologic viscoelastic behavior of the lung parenchyma leads biophysical simulations to fail to capture the energy dissipation and time-lag behaviors that characterize real parenchymal tissue.

\subsection{Viscoelastic \textcolor{black}{Behavior} Results in Increased Lung Volume}
The comparison of total lung volume over a normalized respiratory cycle reveals a divergence between the two modeling frameworks. While both \textcolor{black}{model volume tracks nearly overlap} during the initial phase of inspiration, the viscoelastic model begins to exhibit a greater volume than its purely elastic counterpart approximately halfway through the inhalation phase. This volume surplus persists throughout the remainder of the cycle, with the viscoelastic lung maintaining a higher volume even at the conclusion of exhalation.

This divergence is \textcolor{black}{likely} driven by the time-dependent compliance of the viscoelastic parenchyma. In a purely elastic model, \textcolor{black}{stress depends on the current deformation rather than the deformation history.} In contrast, the viscoelastic model accounts for the internal rearrangement of the tissue matrix under sustained stress. The fact that the viscoelastic volume remains larger at the final exhalation state is particularly significant. It suggests a phase lag in the tissue’s recovery that is dictated by the relaxation time constant $\tau$, which controls the rate of recoil.

\begin{figure}[h!]
        \centering
        \includegraphics[width=0.8\linewidth]{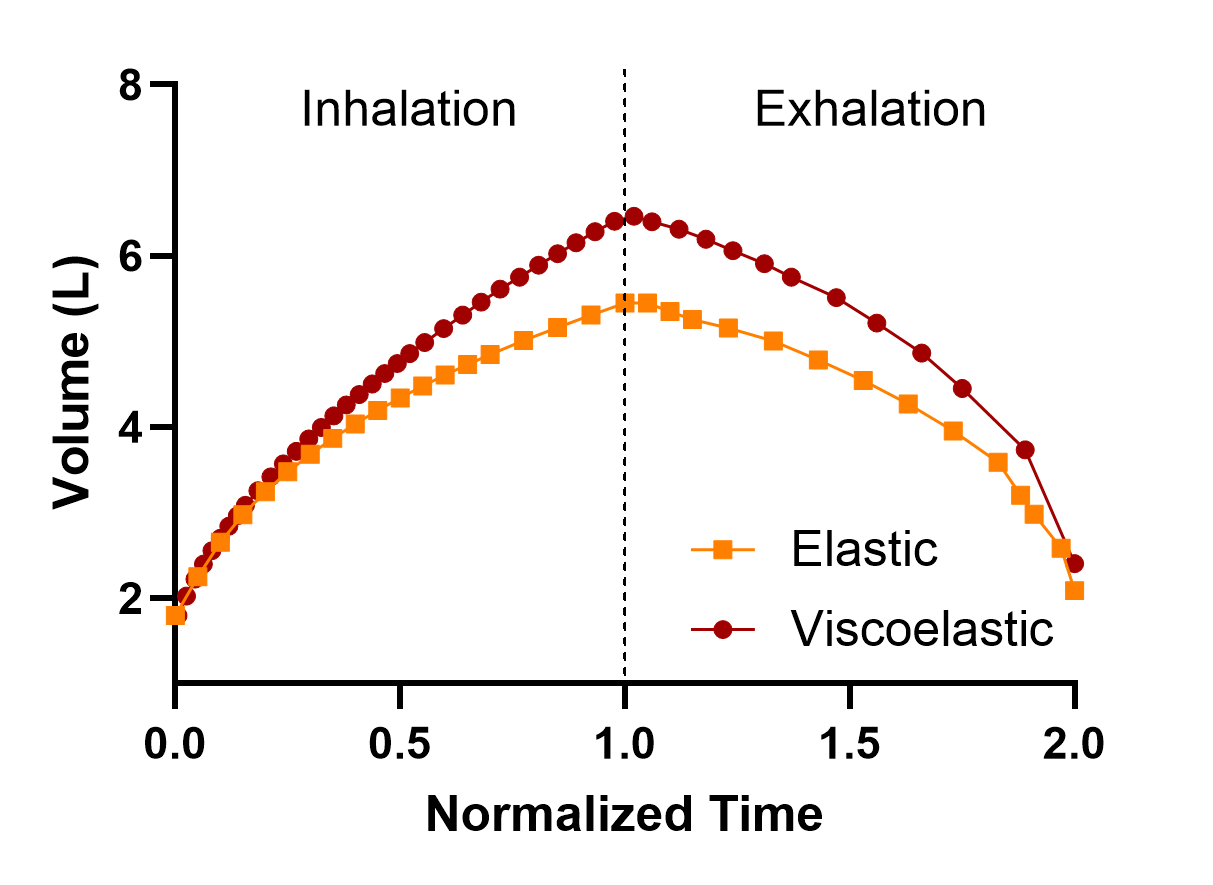}
    \caption{Lung volume as a function of normalized time during inhalation and exhalation for the elastic and viscoelastic models. The viscoelastic model exhibits greater lung volumes than the elastic model beginning approximately halfway through inhalation and continuing through exhalation.}
    \label{fig:strain}
\end{figure}


\section{Discussion}
The results of this study demonstrate that including viscoelasticity in lung biomechanical modeling may be critical for capturing a more physiologically realistic mechanical state of the lung parenchyma. By using a high-fidelity 3D FE model to compare viscoelastic behavior with traditional elastic assumptions, we have identified key discrepancies with significant implications for both clinical diagnostics and our understanding of mechanobiology.

The emergence of a clear hysteresis loop in our viscoelastic models \textcolor{black}{suggests} that energy dissipation is a dominant feature of parenchymal mechanics. While purely elastic models assume that all energy used to expand the lung is recovered during recoil, our findings suggest that a significant portion of the work is dissipated by internal tissue friction. Interestingly, while our models produced P-V loops with hysteresis magnitudes \textcolor{black}{that are qualitatively} comparable to established literature, they did not reproduce the characteristic ``S-shape'' typically seen in clinical inhalation-exhalation curves \cite{Demory2008}. This discrepancy highlights a critical boundary of our current model: the S-shape is largely driven by nonlinear surface tension effects of pulmonary surfactant, whereas our model focuses specifically on the viscous properties of the tissue matrix itself. In clinical contexts like ARDS or pulmonary fibrosis, where lung tissue becomes stiffer and exhibits more pronounced viscous behavior, an elastic model would significantly underpredict the work of breathing required to maintain adequate ventilation. By excluding these dissipative forces, we risk overestimating the efficiency of the respiratory system in diseased states.

The divergence in the volume time-course \textcolor{black}{nearly} halfway through inhalation underscores the impact of viscous \textcolor{black}{behavior} on the lung’s overall expansion. In a purely elastic framework, the lung is modeled as a system that \textcolor{black}{does not depend on loading history}; however, our results indicate that the lung parenchyma behaves more like a yielding matrix that continues to expand under sustained pressure. Thus, considering viscoelasticity provides a more nuanced view of the lung’s functional residual capacity, as the viscoelastic model shows that the lung does not immediately return to baseline. In pathologies like ARDS, where \textcolor{black}{the clinical} objective is to maximize recruitment while minimizing VILI, relying solely on elastic assumptions may lead to underestimation of the actual volume retained in the distal airspaces toward the end of a breath.

Despite these insights, several limitations must be acknowledged. First, this study utilizes single-subject data, which, while providing a high-fidelity proof of concept, does not account for the significant inter-patient variability in lung geometry and material properties. Second, our model lacks direct experimental validation; while the \textcolor{black}{qualitative} trends align with physical expectations, further empirical studies are needed to correlate these simulated strain distributions with in-vivo measurements. Third, we chose to simplify the viscoelastic behavior of the lung parenchyma by setting the deviatoric and volumetric relaxation constants equal to each other. This simplification may bias the simulated P-V behavior, as in-vivo relaxation rates for these \textcolor{black}{separate} deformation components may differ. Finally, the assumptions about airway structure in our FE model remain simplified. The complex, branching architecture of the bronchial tree likely introduces local heterogeneities in stress that are not fully captured by our current mesh.

Our future work will incorporate a surface tension element to capture the characteristic S-shape of the P-V loop and investigate the isolated contributions and interactions between tissue viscoelasticity and surfactant dynamics. Correlation between these 3D FE results and independent image-derived kinematics derived from in-vivo non-rigid image registration (NRIR) will provide the necessary validation of our simulation framework \cite{Bhatt2026-ew,Neelakantan2024}. Finally, expanding the model to include parameters for regional fibrotic or emphysematous tissue will allow for patient-specific parametric testing to optimize protective ventilation strategies.

In conclusion, these findings indicate that incorporating viscoelasticity can materially change predicted lung mechanics and should be considered when estimating hysteresis, residual volume, and work of breathing. We have shown that viscosity notably alters global lung function, such as modulating end-inspiratory volume, and results in significant energy dissipation that purely elastic models overlook.

\bibliographystyle{ieeetr}
\bibliography{Refs}

\end{document}